\documentclass[aps,pra,superscriptaddress,twocolumn]{revtex4-2}

\usepackage[utf8]{inputenc}
\usepackage[version=3]{mhchem}
\usepackage{amsmath}
\usepackage{amsfonts}
\usepackage{braket}
\usepackage{url}
\usepackage[colorlinks=true, citecolor=blue,allcolors=blue]{hyperref}
\usepackage[draft]{graphicx}
\usepackage{color}
\usepackage{float}
\usepackage[export]{adjustbox}
\usepackage{wrapfig}
\usepackage{array,multirow}
\usepackage{tabularx}
\usepackage[normalem]{ulem}
\usepackage{color}
\usepackage{cancel}
\definecolor{my_red}{rgb}{.7,0,0}
\definecolor{my_green}{rgb}{0,.7,0}
\definecolor{my_blue}{rgb}{0,0,.7}
\definecolor{my_purple}{rgb}{.7,0,.7}
\usepackage{lipsum}

\renewcommand{\vec}[1]{\mathbf{#1}}

\makeatletter
\renewcommand\frontmatter@abstractwidth{\dimexpr\textwidth-1in\relax}
\makeatother

\begin{document}

\title{Momentum-resolved photoelectron interferometry of charge migration and photoionization time delays}
\date{\today}

\author{Kyle~A.~Hamer}
\email{kyle.hamer@ucf.edu}
\affiliation{Department of Physics, University of Central Florida, Orlando, FL 32816, USA}

\author{Nicolas Douguet}
\email{nicolas.douguet@ucf.edu}
\affiliation{Department of Physics, University of Central Florida, Orlando, FL 32816, USA}

%%%%%%%%%%%%%%%%%%%%%%%%%%%%%%%%%%%%%%%%%%%%%%%%%%%%%%%%%%%%%%%%%%%%%%%%%
% I. ABSTRACT
%%%%%%%%%%%%%%%%%%%%%%%%%%%%%%%%%%%%%%%%%%%%%%%%%%%%%%%%%%%%%%%%%%%%%%%%%

\begin{abstract}
We theoretically investigate charge migration (CM) dynamics in the molecular hydrogen ion ($\text{H}_{2}^{+}$) using the time-dependent quantum chemistry code ATTOMESA. After preparing the system in a superposition of the ground and first excited states, we analyze molecular-frame photoelectron momentum distributions (PMDs) generated by delay-dependent few-cycle laser pulses. Using an analytical model, perturbation theory, and full \emph{ab initio} time-dependent simulations, we demonstrate that the asymmetry of these PMDs oscillates at the exact frequency of the underlying CM. Furthermore, we show that when the laser polarization is perpendicular to the molecular axis, two-center Coulomb scattering and phase-space interference is effectively suppressed, allowing the PMD asymmetry to serve as a direct probe of the time-dependent expectation value of the bound wavepacket's linear momentum. We also successfully reconstruct the differential photoionization time delay between the \emph{gerade} and \emph{ungerade} molecular orbitals for a wide range of photoelectron momenta. Finally, we explore how this technique, which we call interferometric photoionization phase tomography (IPPT), can be applied to other diatomic molecules.
\end{abstract}

\maketitle

%%%%%%%%%%%%%%%%%%%%%%%%%%%%%%%%%%%%%%%%%%%%%%%%%%%%%%%%%%%%%%%%%%%%%%%%%
% I. INTRODUCTION
%%%%%%%%%%%%%%%%%%%%%%%%%%%%%%%%%%%%%%%%%%%%%%%%%%%%%%%%%%%%%%%%%%%%%%%%%

\section{Introduction}

Upon interaction with an intense laser field, the bound electrons in an atom or molecule serve as the first responders, driving dynamics on an attosecond ($1\ \text{as} = 10^{-18}\ \text{s}$) timescale. Capturing these ultrafast electron dynamics in real time is therefore critical to our understanding of the subsequent structural and chemical changes in the molecule \cite{remacle1998, breidbach2003, lepine2014, nisoli2017, alexander2025, constant2025, leone2014}. One example of these ultrafast dynamics, charge migration (CM), has attracted significant interest in the nearly three decades since its discovery in 1999 by Cederbaum and Zobeley \cite{cederbaum1999}. In its narrowest sense, CM refers specifically to many-body electron dynamics driven entirely by electronic correlation and relaxation effects following the sudden ionization of a multi-electron system; however, in modern attosecond literature, the term is frequently extended to describe any time-dependent oscillation of electron density driven by the coherence of an arbitrary superposition of electronic states \cite{calegari2016, worner2017, mauger2025}.

There have been a number of theoretical studies of CM in small molecules using time-dependent density functional theory (TDDFT) \cite{folorunso2021, folorunso2023, mansson2021, khalili2021, bruner2017, he2022} or other correlated approaches \cite{lunnemann2008, kuleff2013, lara-astiaso2017, kwok2019, belles2023, chordiya2023}, aiming to characterize, categorize, and control these ultrafast electron dynamics. In parallel, despite the many challenges of attosecond metrology, advances in laser technology \cite{krausz2009, young2018}---specifically, the development of intense, controllable few-femtosecond light pulses---has enabled the experimental observation of CM across a variety of molecular systems. Several techniques have been used to study CM, including X-ray absorption spectroscopy (XAS) \cite{goulielmakis2010, barillot2022, matselyukh2022}, photoelectron spectroscopy (PES) \cite{calegari2014, stolow2004, ayuso2017, lara-astiaso2018}, and high-harmonic spectroscopy (HHS) \cite{kraus2015, he2022, kraus2013, peng2019, hamer2024, jiang2020}. Together, these complementary theoretical and experimental advances have transformed CM from a purely conceptual phenomenon into an avenue for chemical control.

In this paper, we simulate ultrafast electron dynamics in the simplest possible system that supports CM: the molecular hydrogen ion, $\text{H}_{2}^{+}$. As a one-electron system, $\text{H}_{2}^{+}$ is entirely free of electron correlation effects, meaning the observed dynamics represent pure, single-particle quantum mechanics rather than correlation-driven CM in the traditional sense. This simplicity, however, makes it an ideal prototype for isolating the laser-matter interaction physics. For this purpose, we use the ATTOsecond Molecular Electronic Structure Application (ATTOMESA) \cite{hamer2025}, a time-dependent quantum chemistry code custom-built for attosecond science, with a particular emphasis on the interaction of atoms and molecules with intense laser fields. Using delay-dependent molecular-frame photoelectron momentum distributions (PMDs), we are able to extract (1) both the frequency and phase of the underlying CM dynamics, as well as (2) the differential photoionization time delay between the participating states as a function of photoelectron momentum.

The paper is organized as follows: Section II describes our methodology, detailing how ATTOMESA is able to accurately describe PES of an $\text{H}_{2}^{+}$ molecule undergoing CM, and provides an analytical model for our system to test our results against. Section III presents our novel methodology, which we call interferometric photoionization phase tomography (IPPT). We show PMDs as a function of the delay between the the applied laser pulse and the initiation of the CM dynamics, details how to extract the wealth of information within them, and explores the sensitivity of these results to variations in the laser parameters. Lastly, in Section IV, we summarize our results and explore how this methodology can be expanded to other diatomic molecules, including heteronuclear diatomic molecules. Unless otherwise stated, atomic units (a.u.) are used throughout the paper.

\makeatletter
\renewcommand\frontmatter@abstractwidth{\dimexpr\textwidth-1in\relax}
\makeatother
\bibliographystyle{apsrev4-1}

%%%%%%%%%%%%%%%%%%%%%%%%%%%%%%%%%%%%%%%%%%%%%%%%%%%%%%%%%%%%%%%%%%%%%%%%%
% II. METHODOLOGY
%%%%%%%%%%%%%%%%%%%%%%%%%%%%%%%%%%%%%%%%%%%%%%%%%%%%%%%%%%%%%%%%%%%%%%%%%

\section{Methodology}

%%%%%%%%%%%%%%%%%%%%%%%%%%%%%%%%%%%%%%%%%%%%%%%%%%%%%%%%%%%%%%%%%%%%%%%%%
% II. A. Overview of ATTOMESA
%%%%%%%%%%%%%%%%%%%%%%%%%%%%%%%%%%%%%%%%%%%%%%%%%%%%%%%%%%%%%%%%%%%%%%%%%

\subsection{Overview of ATTOMESA}

\subsubsection{Ground-State Calculation}

We first review the essential details of how ATTOMESA models laser-molecule interactions; for more details and benchmarking, see Ref.~\cite{hamer2025}.

ATTOMESA's simulation volume is divided into two distinct regions: a central spherical volume of radius $R_{m}$, denoted $\Omega_{m}$, and a spherical shell extending from $R_{m}$ to a radius $R_{e}$, denoted $\Omega_{e}$. ATTOMESA uses a hybrid basis \cite{rescigno2005, yip2008} in which molecular orbitals (MOs), constructed from linear combinations of Gaussian-type orbitals (GTOs) \cite{boys1960, schaefer1977} centered on each atom, are complemented by finite-element discrete-variable representation (FEDVR) functions \cite{rescigno2000, power2012} centered at the origin. These MOs are confined to the molecular region $\Omega_{m}$, while the FEDVR functions span both the molecular region $\Omega_{m}$ and the external region $\Omega_{e}$. For multi-electron calculations, MOs can be obtained in various ways---as an example, from Hartree-Fock calculations; however, for the one-electron system we consider here, the MOs are obtained simply by diagonalizing the Hamiltonian in the GTO basis. 

To define the FEDVR functions, the radial space is further segmented into $N$ discrete elements, bounded by coordinates $0 \leq R_{1} \leq R_{2} \leq \cdots \leq R_{N} \equiv R_{e}$. (Note that the radius of the molecular region $R_{m}$ must also coincide with one of these coordinates.) Within each element, a local basis is formed using Lagrange-Lobatto interpolating polynomials \cite{rescigno2000, manopoulos1988}:
\begin{equation}\label{eq:fimr}
    f_{i,m}(r) = \begin{cases}
        \prod_{j \neq m} \frac{r - r_{i,j}}{r_{i,m} - r_{i,j}}, &R_{i-1} \leq r \leq R_{i},\\
        0, &\text{otherwise},
    \end{cases}
\end{equation}
where $i = 1 \ldots N$, such that $f_{i,m}(r_{i,m^{\prime}}) = \delta_{m,m^{\prime}}$. The $n$ mesh points $r_{i,m}$ ($m = 1, \ldots, n$) and their corresponding integration weights $w_{i,m}$ are obtained from a Gauss-Lobatto quadrature \cite{manopoulos1988, krylov2006}. We must take special care at the boundary between two elements since $r_{i-1,n} = r_{i,1}$; the continuity condition is applied by combining the piecewise functions $f_{i-1,n}$ and $f_{i,1}$ into a single ``bridge'' function $\chi_{i,1}$, such that we create a continuous basis that spans all elements by defining
\begin{equation}\label{eq:chiimr}
    \begin{cases}
        \chi_{i,1}(r) = (f_{i-1,n}(r) + f_{i,1}(r)) / \sqrt{w_{i-1,n} + w_{i,1}}\ ,\\
        \chi_{i,m}(r) = f_{i,m}(r) / \sqrt{w_{i,m}} \quad (m = 2, \ldots, n-1)\ .
    \end{cases}
\end{equation}
This basis is orthonormal only within the context of this Gauss-Lobatto quadrature:
\begin{align}\label{eq:fedvr_ortho}
    \int_{0}^{\infty} \chi_{i,m}(r)\, \chi_{i^{\prime},m^{\prime}}(r)\, \mathrm{d}r &\approx \sum_{j=1}^{n} \chi_{i,m}(r_{i,j})\, \chi_{i^{\prime},m^{\prime}}(r_{i,j}) w_{i,j} \nonumber\\ &= \delta_{i,i^{\prime}}\, \delta_{m,m^{\prime}}
\end{align}
It follows that any local radial operator (such as the potential operator $\hat{V}$) is diagonal in this basis, allowing electronic integrals in the external region $\Omega_{e}$ to be evaluated directly via the Gauss-Lobatto quadrature. Also note that through Eq.~{\ref{eq:fimr}}, the radial FEDVR functions $\chi_{i,m}(r)$ have an underlying continuous representation that can be used to evaluate the wave function at any value of $r$. 

The hybrid basis used by ATTOMESA consists of MOs and spherical FEDVR functions:
\begin{equation}
    \chi_{\beta}(\vec{r}) = \frac{1}{r} \chi_{i,m}(r) X_{lm_{l}}(\hat{r})\ ,
\end{equation}
where $X_{\ell m_{\ell}}(\hat{r})$ are real spherical harmonics and $\beta \equiv \{i, m, \ell, m_{\ell}\}$ collects the indices of both the radial FEDVR function and the angular quantum numbers. Note that from this point on, ``FEDVR functions'' may be shortened to ``FEDVRs''.

Within the molecular region $\Omega_{m}$, we use a multi-center grid constructed from a modified version of the scheme originally introduced by Becke in 1988 \cite{becke1988}. In Becke's original scheme, space is divided into overlapping ``fuzzy'' Voronoi polyhedra, defined by weight functions $w_{a}(\vec{r})$ for each atomic center $a$ positioned at $\vec{R}_{a}$. Every atomic integration region is subdivided into a set of spherical shells, where 3D quadrature points are constructed as a product of Gauss-Legendre radial nodes and a Lebedev angular grid \cite{lebedev1975}. To prevent the need for each atomic grid to span the entire continuum quantization volume, severely limiting the treatment of polyatomic systems, we truncate these weight functions using a smooth, monotonic function $p(r)$: $\tilde{w}_{a}(\vec{r}) = w_{a}(\vec{r}) \cdot p(|\vec{r} - \vec{R}_{a}|)$ \cite{gharibnejad2021}. Thus each atomic grid is confined to a specific, well-defined radius within $\Omega_{m}$. To capture the remaining interstitial and asymptotic space within $\Omega_{m}$, a ``master'' grid is placed at the origin. The master-grid weights are defined as $w_{0}(\vec{r}) = 1 - \sum_{a}w_{a}(\vec{r})$, with $w_{0}(\vec{R}_{a})=0\ \forall\ a$. Consequently, any electronic integral can be decomposed as
\begin{align}
    I = \int_{\Omega_{m}} f(\vec{r})\, \mathrm{d}^{3}\vec{r} &= \left(\sum_{a} \int_{\Omega_{m}} \tilde{w}_{a}(\vec{r}) f(\vec{r})\, \mathrm{d}^{3}\vec{r}\right) \nonumber\\ 
    &+ \int_{\Omega_{m}} w_{0}(\vec{r}) f(\vec{r})\, \mathrm{d}^{3}\vec{r}\ .
\end{align}
Within $\Omega_{m}$, the FEDVRs are treated on the same footing as the GTOs, \emph{i.e.} we evaluate all integrals directly, yielding results that are essentially exact. After tabulating the GTOs, the action of the Laplacian on the GTOs, and the FEDVRs on the multi-center Becke grid, we can calculate all of the matrix elements needed to construct the field-free Hamiltonian $\hat{H}_{0} = \hat{T} + \hat{V}$ and the interaction Hamiltonian $\hat{H}_{\text{int}} = \vec{r} \cdot \vec{E}(t)$ within the above-defined hybrid basis.

However, this hybrid basis is \emph{not} an orthonormal one: while the MOs form an orthonormal set, the FEDVRs are only approximately orthonormal in $\Omega_{m}$ when evaluated within the modified Becke scheme. (This does not compromise accuracy in the external region $\Omega_{e}$ provided the Gauss-Lobatto rule is applied consistently and the FEDVR basis is sufficiently dense to represent the continuum wave function.) Therefore, we proceed in three steps: (1) construct an orthonormal basis of FEDVRs within $\Omega_{m}$; (2) construct pure FEDVRs orthogonal to the MOs; and (3) construct mixed MO-FEDVR functions orthogonal to the MOs. As a result, we obtain a fully-orthonormal basis consisting of MOs, pure FEDVRs, and mixed MO-FEDVRs in $\Omega_{m}$, together with pure FEDVRs in $\Omega_{e}$. The eigenstates $\ket{\Phi_{n}}$ of the system and their corresponding energies, defined by the time-independent Schr\"{o}dinger equation $\hat{H}_{0}\ket{\Phi_{n}} = E_{n} \ket{\Phi_{n}}$, are obtained by diagonalizing the field-free Hamiltonian $\hat{H}_{0}$. 

\subsubsection{Time-Dependent Calculation}

The time-dependent Schr\"{o}dinger equation for a molecule interacting with an electric field, using the dipole approximation and in the length gauge, is given by
\begin{equation}\label{eq:tdse}
    i \frac{\partial}{\partial t} \ket{\psi(t)} = [\hat{H}_{0} + \hat{H}_{\text{int}}(t)]\, \ket{\psi(t)}
\end{equation}
To suppress unphysical reflections of the outgoing wave packet, we use a complex absorbing potential (CAP), implemented as an imaginary quartic potential acting at the outermost region of the grid. To propagate the wavefunction in time, we use the second-order split-operator method:
\begin{align}\label{eq:time-prop}
    \ket{\psi(t + \Delta t)} &\approx e^{-i\hat{H}_{0}\Delta t/2}\, e^{-i\hat{H}_{\text{int}}(t + \Delta t/ 2)\cdot \Delta t} \nonumber\\
    &\cdot e^{-i\hat{H}_{0} \Delta t/2}\, e^{-i \hat{V}_{\text{CAP}}\Delta t}\, \ket{\psi(t)}
\end{align}
As a local operator, $\hat{V}_{\text{CAP}}$ is diagonal in the basis of external FEDVRs and its action is thus trivial. The action of $\exp{[-i \hat{\mathcal{H}}_{\text{int}}(t)\Delta t]}$ is evaluated in the orthonormal hybrid basis, exploiting the sparsity of $\hat{H}_{\rm int}$ in the external region. Here, we evaluate the exponential using the matrix-inversion method (MIM) \cite{alexei2010}. On the other hand, the action of $\exp[-i\hat{\mathcal{H}}_{0}\,\Delta t/2]$ is carried out directly in the eigenbasis of the field-free Hamiltonian, allowing the field-free time propagation to be evaluated without approximation. In addition, since $\hat{\mathcal{H}}_{0}$ is time independent, its diagonal representation can be computed once before the time propagation and subsequently applied whenever needed.

\subsubsection{Calculation of Photoelectron Momentum Distribution}

\begin{figure*}[t]
    \centering
    \includegraphics[width=0.95\textwidth]{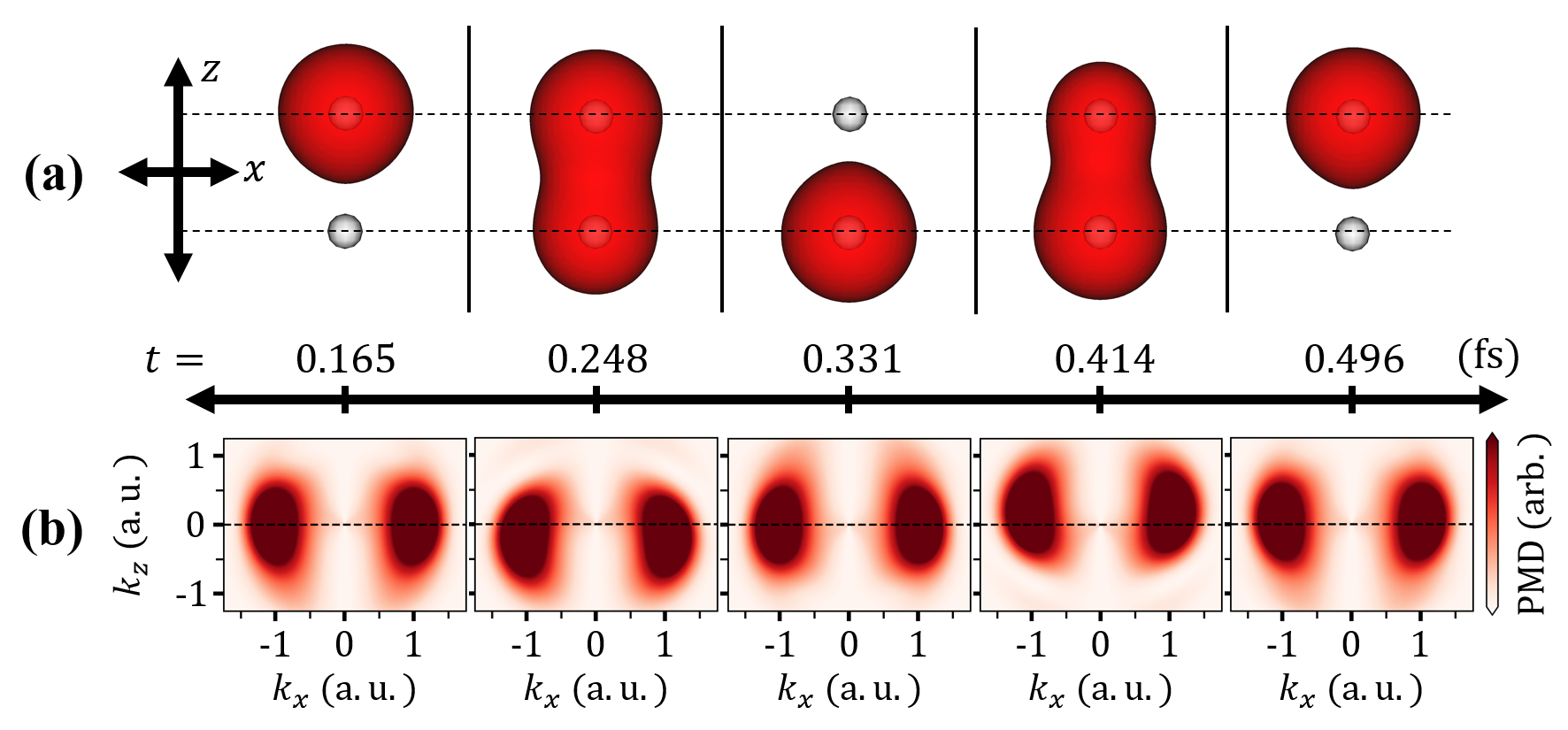}
    \caption{(a) Snapshots of the time-dependent electron density $\rho(\vec{r}, t) \equiv |\braket{\vec{r} | \psi_{\circ}(t)}|^{2}$ using the bound wavefunction $\ket{\psi_{\circ}(t)}$ given in Eq.~{\ref{eq:bound_wfn}}. (b) Corresponding delay-dependent PMDs using a 50-eV, $10^{14}\ \text{W}/\text{cm}^{2}$, 4-optical-cycle pulse polarized perpendicular to the molecular axis.}
    \label{fig:M2}
\end{figure*}

For a given angular momentum channel $\alpha \equiv (\ell, m_{\ell})$ and energy $E>0$, we obtain the energy-normalized scattering states $\ket{\psi_{\alpha E}^{-}}$ with incoming-wave boundary conditions using a method similar to the one described in Ref.~\cite{borras2024}, with the major departure being the use of FEDVRs rather than B-splines~\cite{hamer2025}. Using these scattering states as a basis, we can derive scattering wavefunctions for photoelectrons with a well-defined momentum $\vec{k}$:
\begin{equation}\label{eq:psi_k}
    \ket{\psi_{\vec{k}}} = \sum_{\alpha} i^{\ell} e^{-i\sigma_{\ell}(k)} X_{\alpha}(\hat{k})\, \ket{\psi_{\alpha E}^{-}}\ ,
\end{equation}
where $E = k^{2}/2$, $\sigma_{\ell_\alpha}(k)=\arg[\Gamma(\ell_\alpha+1+iZ/k)]$ is the Coulomb phase shift, and $X_{\alpha}(\hat{k})$ are real spherical harmonics. Then, after the time propagation, the photoelectron momentum distribution (PMD) is obtained using
\begin{equation}\label{eq:pmd}
    \mathcal{P}(\vec{k}) = \big{|} \braket{\psi_{\vec{k}} | \Psi(t \rightarrow \infty)} \big{|}^{2}\ .
\end{equation}
As an example, some PMDs are shown in Figure~{\ref{fig:M2}}(b).

%%%%%%%%%%%%%%%%%%%%%%%%%%%%%%%%%%%%%%%%%%%%%%%%%%%%%%%%%%%%%%%%%%%%%%%%%
% II. B. Simulation Details
%%%%%%%%%%%%%%%%%%%%%%%%%%%%%%%%%%%%%%%%%%%%%%%%%%%%%%%%%%%%%%%%%%%%%%%%%

\subsection{Simulation Details}

\begin{table}[t]
    \centering
    \begin{tabular}{|c|c|c|}
        \hline
        State & Reference \cite{madsen1970} & ATTOMESA\\
        \hline \hline
        $1s\sigma_{g}$ & -1.10263421 & -1.10263299\\
        $2p\sigma_{u}$ & -0.66753439 & -0.66753333\\
        $2p\pi_{u}$    & -0.42877182 & -0.42876975\\
        $2s\sigma_{g}$ & -0.36086488 & -0.36086440\\
        $3p\sigma_{u}$ & -0.25541317 & -0.25541301\\
        \hline
    \end{tabular}
    \caption{Energies for the 5 lowest-lying electronic states of H$_{2}^{+}$. All energies are listed in Hartrees.}
    \label{tab:1}
\end{table}

$\text{H}_{2}^{+}$ in its equilibrium geometry is described as follows: two hydrogen atoms are placed at $(0, 0, \pm 1)$ a.u., each surrounded by a Becke grid with a radius of 30 a.u. The master grid extends to a radius $R_{m} = 40$ a.u. Each hydrogen atom is described by 8 $s$-type GTOs, with exponents 0.3048, 0.7107, 1.7949, 4.9151, 15.0183, 54.6980, 254.0177, and 1776.776. These GTOs alone are \emph{not} sufficient to describe even the $1s\sigma_{g}$ state of $\text{H}_{2}^{+}$: when using only this GTO basis we obtain a ground-state energy of -0.8330 H, far from the expected value of -1.1026 H. We therefore supplement the GTO basis with FEDVR functions defined on a radial grid centered on the origin and extending to $R_{e} = 200$ a.u., for values of $\ell \leq 10$.

In Table~\ref{tab:1}, we report the energies of the 5 lowest-lying bound states of $\text{H}_{2}^{+}$ computed with ATTOMESA, alongside the reference values from Madsen and Peek~{\cite{madsen1970}}. We note that, as evidenced by the tabulated $2p\pi_{u}$ energy, ATTOMESA can accurately reproduce $\pi$-type MOs even without $p$-type GTOs.

\begin{figure}[t]
    \centering
    \includegraphics[width=0.95\columnwidth]{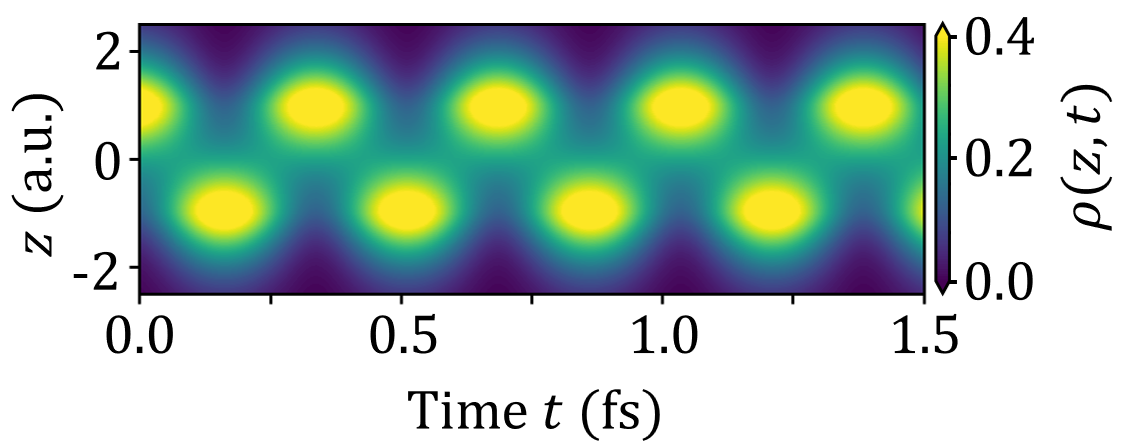}
    \caption{Charge migration dynamics in $\text{H}_{2}^{+}$, starting from an initial superposition of the ground and first excited states, with a period of 0.3493 fs.}
    \label{fig:M1}
\end{figure}

To induce charge migration along the molecular axis of $\text{H}_{2}^{+}$, we prepare the system in a superposition of the ground state $\ket{1s \sigma_{g}}$ and the first excited state $\ket{2p \sigma_{u}}$. The field-free time-dependent wavefunction is then
\begin{equation}\label{eq:bound_wfn}
    \ket{\psi_{\circ}(t)} = d_{g}e^{-iE_{g}t}\ket{1s\sigma_{g}} + d_{u}e^{-iE_{u}t}\ket{2p\sigma_{u}}\ ,
\end{equation}
where $d_{g} = \sqrt{0.9}$ and $d_{u} = \sqrt{0.1}$ are the initial populations of the ground and first-excited states, respectively, and $E_{g}$ and $E_{u}$ are tabulated in Table~{\ref{tab:1}}. After obtaining $\psi_{g}(\vec{r}) \equiv \braket{\vec{r}|1s\sigma_{g}}$ and $\psi_{u}(\vec{r}) \equiv \braket{\vec{r}|2p\sigma_{u}}$ using the Multiwfn package~\cite{lu2024}, we integrate the probability density over the directions perpendicular to the molecular axis to obtain the signal $\rho(z,t)$ shown in Figure~{\ref{fig:M1}}:
\begin{equation}\label{eq:ff_dens}
    \rho(z, t) = \iint_{\mathbb{R}^{2}} \big{|} \braket{\vec{r}|\psi_{\circ}(t)} \big{|}^{2}\, \mathrm{d}x\, \mathrm{d}y\ .
\end{equation}

In all calculations presented in this work, we use a linearly-polarized laser pulse with a $\sin^{2}$ envelope:
\begin{equation}\label{eq:efield}
    \vec{\mathcal{E}}(t) = \mathcal{E}_{0} \sin^{2}\left(\frac{\pi t}{nT}\right) \cos\left(\frac{2\pi t}{T} + \phi\right)\, \hat{\varepsilon},
\end{equation}
defined from $0 \leq t \leq nT$. Here $\mathcal{E}_{0}$ is the electric field amplitude, $T$ is the optical period, $\hat{\varepsilon}$ is the polarization direction (either $\hat{z}$ or $\hat{x}$), $n$ is the number of cycles, and $\phi$ is the carrier-envelope phase (CEP). This electric field can be delayed by a time $\tau$ by defining $\vec{\mathcal{E}}[\tau](t) \equiv \vec{\mathcal{E}}(t-\tau)$.

%%%%%%%%%%%%%%%%%%%%%%%%%%%%%%%%%%%%%%%%%%%%%%%%%%%%%%%%%%%%%%%%%%%%%%%%%
% II. C. Simplified Model
%%%%%%%%%%%%%%%%%%%%%%%%%%%%%%%%%%%%%%%%%%%%%%%%%%%%%%%%%%%%%%%%%%%%%%%%%

\subsection{Simplified Model}

In each column of Figure~{\ref{fig:M2}}, we show (a) a snapshot of the time-dependent electron density $\rho(\vec{r}, t) \equiv |\braket{\vec{r} | \psi_{\circ}(t)}|^{2}$ using the bound wavefunction $\ket{\psi_{\circ}(t)}$ given in Eq.~{\ref{eq:bound_wfn}}, and (b) the corresponding PMD, using a 50-eV, $10^{14}\ \text{W}/\text{cm}^{2}$, 4-optical-cycle pulse polarized perpendicular to the molecular axis. Intriguingly, the PMD is most symmetric about the $k_{z} = 0$ axis when the electron density is most asymmetric, and vice versa: in the first column, the electron density is localized on the top hydrogen atom, and the PMD is roughly symmetric. In the second column, the electron density is roughly symmetric (traveling towards the bottom hydrogen atom), and the PMD is skewed towards negative values of $k_{z}$. In the third column, the electron density is localized on the bottom hydrogen atom and the PMD is again roughly symmetric. Thus, we surmise that there is an apparent connection between the linear momentum of the bound wavepacket (related to the current density rather than the instantaneous electron density) and the linear momentum of the resulting photoelectron at the detector. In this section we use the TDSE to mathematically justify this behavior.

When the system of Eq.~{\ref{eq:bound_wfn}} is exposed to the external field of Eq.~{\ref{eq:efield}}, some of this bound wavefunction is ionized; the total wavefunction can then be expressed as
\begin{align}\label{eq:tot_wfn}
    \ket{\Psi(t)} &= d_{g}(t)e^{-iE_{g}t} \ket{1s\sigma_{g}} + d_{u}(t)e^{-i E_{u}t -i\varphi_{0}} \ket{2p\sigma_{u}} \nonumber\\
    &\quad + \int c(\vec{k},t) e^{-iE_{k}t} \ket{\psi_{\vec{k}}}\, \mathrm{d}^{3}\vec{k}\ ,
\end{align}
where the scattering wavefunctions $\ket{\psi_{\vec{k}}}$ are defined by Eq.~{\ref{eq:psi_k}}. Note that the populations of the ground and first excited states are now time-dependent due to the ionizing laser pulse, and that for completeness' sake we have added an arbitrary phase $\varphi_{0}$ between the two states.

Inserting the above wavefunction into the TDSE (Eq.~{\ref{eq:tdse}}) and projecting onto $\ket{\psi_{\vec{k}}}$, we obtain
\begin{align}
    i \frac{\mathrm{d}c(\vec{k}, t)}{\mathrm{d}t} e^{-iE_{k}t} &= - d_{g}(t) \mu_{\vec{k}g} \mathcal{E}(t) e^{-iE_{g}t} \nonumber\\
    &\quad - d_{u}(t)\mu_{\vec{k}u} \mathcal{E}(t)e^{-iE_{u}t-i\varphi_{0}}\ ,
\end{align}
where we have defined $\mu_{\vec{k}g} \equiv \braket{\psi_{\vec{k}} | \hat{\mu} | 1s\sigma_{g}}$ and $\mu_{\vec{k}u} \equiv \braket{\psi_{\vec{k}} | \hat{\mu} | 2p\sigma_{u}}$. Assuming a weak field such that $d_{g}(t) = d_{g}$ and $d_{u}(t) = d_{u}$, we integrate both sides with respect to time to find an expression for $c(\vec{k}, t)$:
\begin{align}
    c(\vec{k},t) &= i d_{g}\mu_{\vec{k}g} \int_{-\infty}^{t}\mathcal{E}(t^{\prime}) e^{i(E_{k} - E_{g}) t^{\prime}}\, \mathrm{d}t^{\prime}\nonumber\\
    &\quad + i d_{u}e^{-i\varphi_{0}}\mu_{\vec{k}u} \int_{-\infty}^{t}\mathcal{E}(t^{\prime}) e^{i(E_{k} - E_{u}) t^{\prime}}\, \mathrm{d}t^{\prime}\ .
\end{align}
After the pulse has ended, $c(\vec{k}, t \rightarrow \infty)$ is equal to
\begin{align}
    c(\vec{k}, t \rightarrow \infty) &= id_{g} \mu_{\vec{k}g} \tilde{\mathcal{E}}(E_{k} - E_{g}) e^{i(E_{k}-E_{g})\tau} \nonumber\\
    &+ id_{u} \mu_{\vec{k}u} \tilde{\mathcal{E}}(E_{k} - E_{u}) e^{i(E_{k}-E_{u})\tau - i\varphi_{0}}\ ,
\end{align}
where $\tilde{\mathcal{E}}(\omega)$ is the Fourier transform of the time-dependent electric field $\mathcal{E}(t)$.

The photoelectron momentum distribution (PMD) for this system is defined by Eq.~{\ref{eq:pmd}}; however, since $\braket{\psi_{\vec{k}} | 1s\sigma_{g}} = \braket{\psi_{\vec{k}} | 2p\sigma_{u}} = 0$, only the continuum part of the wavefunction of Eq.~{\ref{eq:tot_wfn}} contributes to the PMD:
\begin{align}
    \mathcal{P}(\vec{k}) &\equiv \big{|} \braket{\psi_{\vec{k}} | \Psi(t)} \big{|}^{2} = \big{|} c(\vec{k}, \infty) \big{|}^{2}
\end{align}
and so we define the asymmetry $\mathcal{A}(\vec{k})$ of the PMD as 
\begin{align}
    \mathcal{A}(\vec{k}) &\equiv \mathcal{P}(\vec{k}) - \mathcal{P}(-\vec{k}) \label{eq:pmd_asym1}\\
    &\propto \big{|} \mu_{\vec{k}g} \big{|} \big{|} \mu_{\vec{k}u} \big{|} \cdot \cos{\left(\Delta E \cdot \tau + \varphi_{0} + \Delta \phi(\vec{k})\right)} \label{eq:pmd_asym2}
\end{align}
where $\Delta E \equiv E_{u} - E_{g}$ and 
\begin{equation}
    \Delta \phi(\vec{k}) \equiv \text{arg}[\mu_{\vec{k}u}] - \text{arg}[\mu_{\vec{k}g}]\ . \label{eq:phase}
\end{equation}
Eq.~\ref{eq:pmd_asym2} suggests that $\mathcal{A}(\vec{k})$ oscillates at the CM frequency $\Delta E$ with respect to the delay $\tau$, but with a photoelectron-momentum-dependent amplitude and phase.

Now, similar to Ref.~{\cite{yuan2018}}, we model each of the hydrogen atoms in the $\text{H}_{2}^{+}$ molecule as $1s$ orbitals, such that
\begin{align}
    \braket{\vec{r}|1s\sigma_{g}} &\equiv \frac{1}{\sqrt{2}} \left[\psi_{1s}\left(|\vec{r} - \tfrac{R}{2}\hat{z}|\right) + \psi_{1s}\left(|\vec{r} + \tfrac{R}{2}\hat{z}|\right)\right]\\
    \braket{\vec{r}|2p\sigma_{u}} &\equiv \frac{1}{\sqrt{2}} \left[\psi_{1s}\left(|\vec{r} - \tfrac{R}{2}\hat{z}|\right) - \psi_{1s}\left(|\vec{r} + \tfrac{R}{2}\hat{z}|\right)\right]
\end{align}
where $R = 2\ \text{a.u.}$ is the equilibrium bond distance and $\psi_{1s}(\vec{r}) = \pi^{-1/2} e^{-r}$. Using the plane-wave approximation $\braket{\vec{r} | \psi_{\vec{k}}} = e^{i\vec{k} \cdot \vec{r}}$, the dipole matrix elements $\mu_{\vec{k}g}$ and $\mu_{\vec{k}u}$ are then equal to
\begin{align}
    \mu_{\vec{k}g} &= (\hat{\varepsilon} \cdot \vec{k}) \cos{\left(\frac{1}{2} \vec{k} \cdot R\hat{z}\right)} \cdot \tilde{\psi}_{1s}(k) \label{eq:ukg}\\
    \mu_{\vec{k}u} &= i (\hat{\varepsilon} \cdot \vec{k}) \sin{\left(\frac{1}{2} \vec{k} \cdot R\hat{z}\right)} \cdot \tilde{\psi}_{1s}(k) \label{eq:uku}
\end{align}
where $\hat{\varepsilon}$ is the polarization of the laser field (here, either $\hat{z}$ or $\hat{x}$) and $\tilde{\psi}_{1s}(k)$ is the Fourier transform of $\psi_{1s}(r)$. Since $\mu_{\vec{k}g}$ is purely real and $\mu_{\vec{k}u}$ is purely imaginary, the phase difference of Eq.~{\ref{eq:phase}} is always equal to $\pm \pi/2$. Thus the asymmetry is
\begin{equation}
    \mathcal{A}(\vec{k},\tau) = C(\vec{k}) \cdot \cos\left(\Delta E \cdot \tau + \varphi_{0} \pm \frac{\pi}{2}\right)\ , \label{eq:pmd_asym3}
\end{equation}
where
\begin{equation}\label{eq:pmd_asym_amp}
    C(\vec{k}) \propto \bigg{|} (\hat{\varepsilon} \cdot \vec{k})^{2} \sin{(kR\cos{\theta})} \bigg{|} \geq 0\ .
\end{equation}

Since the dipole moment of the field-free wavepacket of Eq.~{\ref{eq:bound_wfn}} is
\begin{equation}\label{eq:z_expec}
    \braket{z}(t) = \braket{\psi_{\circ}(t) | \hat{z} | \psi_{\circ}(t)} \propto \cos{(\Delta E \cdot t + \varphi_{0})}\ ,
\end{equation}
the observed phase shift between $\mathcal{A}(\vec{k},\tau)$ and the CM dynamics is $\pm \pi/2$, independent of the detection angle $\theta$. To put it another way, $\mathcal{A}(\vec{k},\tau)$ follows the time-dependent expectation value of the bound wavepacket's linear momentum, $\braket{p_{z}} = \mathrm{d}\braket{z}/\mathrm{d}t$, up to an overall sign, as we suspected from our interpretation of Fig.~{\ref{fig:M2}}.

We conclude this section by summarizing the assumptions made in the derivation of Eq.~{\ref{eq:pmd_asym3}}: (1) the populations of the bound states remain constant despite the action of the laser pulse (the weak-field approximation); (2) the ground and first excited states of $\text{H}_{2}^{+}$ are modeled by linear combinations of spherically-symmetric $1s$ orbitals; and (3) the plane-wave approximation $\braket{\vec{r} | \psi_{\vec{k}}} = e^{i\vec{k} \cdot \vec{r}}$. The geometric phase of Eq.~{\ref{eq:pmd_asym_amp}} would occur even if there was no residual ionic potential; especially at low values of $\theta$, the Coulomb potential on each of the two hydrogen atoms distorts the photoelectron wavefunction, causing the phase shift $\Delta \phi(\vec{k})$ of Eq.~{\ref{eq:phase}} to deviate from $\pm \pi/2$.

%%%%%%%%%%%%%%%%%%%%%%%%%%%%%%%%%%%%%%%%%%%%%%%%%%%%%%%%%%%%%%%%%%%%%%%%%
% III. RESULTS
%%%%%%%%%%%%%%%%%%%%%%%%%%%%%%%%%%%%%%%%%%%%%%%%%%%%%%%%%%%%%%%%%%%%%%%%%

\begin{figure}[t]
    \centering
    \includegraphics[width=0.95\columnwidth]{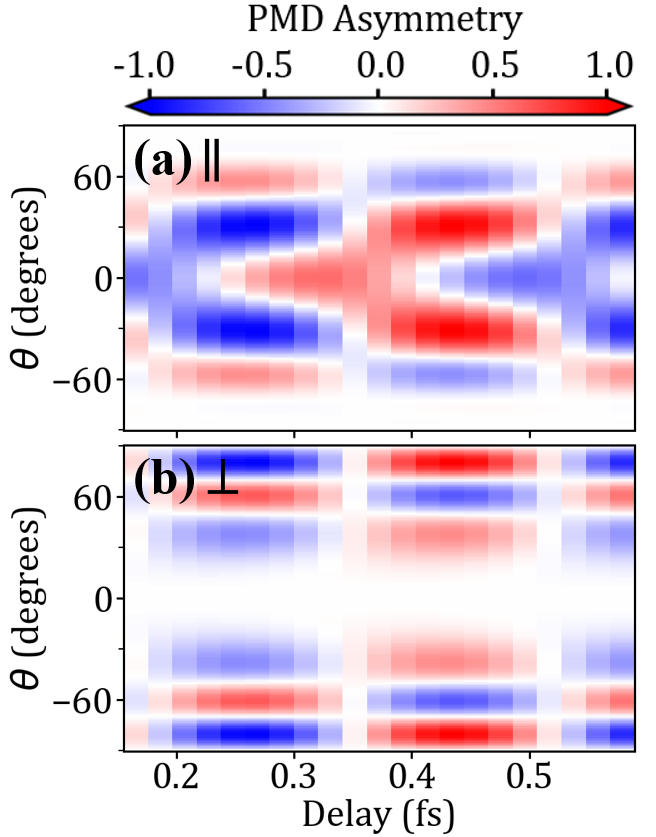}
    \caption{The angular dependence of the asymmetry of the delay-dependent PMDs $\mathcal{A}(\vec{k}, \tau)$ at a fixed photoelectron kinetic energy of 270 eV, when the laser is polarized (a) parallel and (b) perpendicular to the molecular axis.}
    \label{fig:R1}
\end{figure}

\section{Results}

We apply a 300-eV, $10^{14}\ \text{W}/\text{cm}^{2}$, 24-optical-cycle (total duration of 0.3308 fs) $\sin^{2}$ laser pulse to an $\text{H}_{2}^{+}$ molecule that is undergoing the CM dynamics shown in Fig.~{\ref{fig:M1}}. This pulse is delayed by a time $\tau$ with respect to the initiation of the CM dynamics, which we set at $t=0$; thus, the time and delay axes are identical to one another. As a function of this delay, we record the PMD $\mathcal{P}[\hat{\varepsilon}](k, \tau)$ when the laser pulse is polarized parallel ($\hat{\varepsilon} = \hat{z}$) or perpendicular ($\hat{\varepsilon} = \hat{x}$) to the molecular axis. Independent of $\tau$ and of the polarization of the laser pulse, approximately $10^{-7}$ electrons are ionized over the duration of the pulse, thus satisfying the weak-field requirement. 

Asserting that $\vec{k} \cdot \hat{y} = 0$, we rewrite the PMD asymmetry of Eq.~{\ref{eq:pmd_asym1}} in polar coordinates:
\begin{equation}\label{eq:pmd_asym4}
    \mathcal{A}[\hat{\varepsilon}](k, \theta, \tau) \equiv \mathcal{A}[\hat{\varepsilon}](k\cos{\theta}\,\hat{x} + k\sin{\theta}\,\hat{z}, \tau)\ .
\end{equation}
The full four-dimensional data is shown in Figure~S1. To highlight the delay dependence, we choose a photoelectron energy of $E_{\circ} = 300\ \text{eV} - E_{g} = 270\ \text{eV}$ $(k_{\circ} = \sqrt{2E_{\circ}} = 4.45\ \text{a.u.})$, and plot both $\mathcal{A}[\hat{z}](k_{\circ}, \theta, \tau)$ and $\mathcal{A}[\hat{x}](k_{\circ}, \theta, \tau)$ in Figure~{\ref{fig:R1}}(a) and (b), respectively. Both signals have been normalized to 1.

\begin{figure}[t]
    \centering
    \includegraphics[width=0.95\columnwidth]{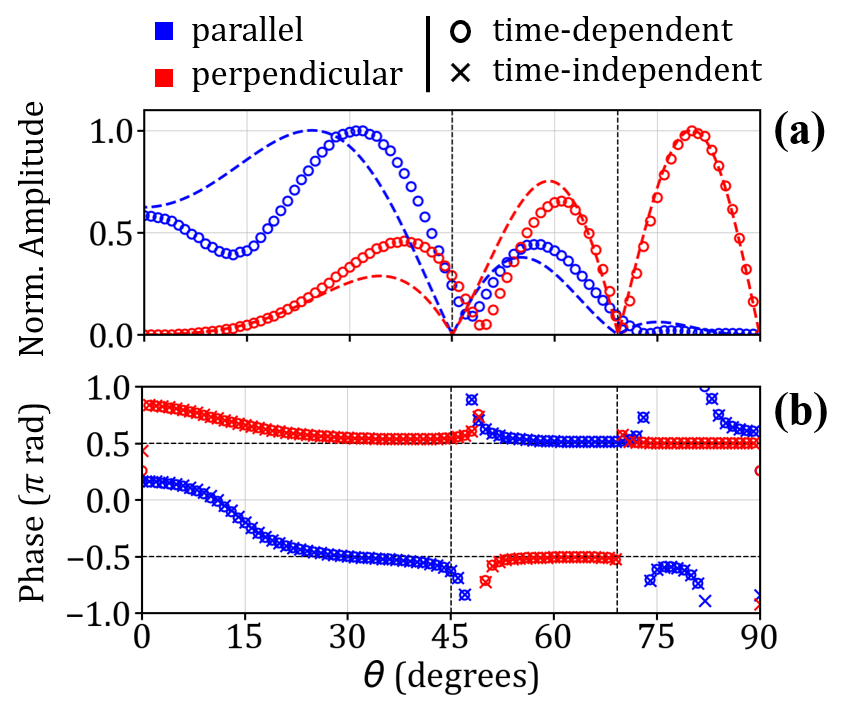}
    \caption{Fitted $\theta$-dependent (a) amplitudes and (b) phases for the delay-dependent PMD asymmetries in Fig.~{\ref{fig:R1}} (hollow circles), for the parallel (blue) and perpendicular (red) cases. The amplitudes in (a) are compared with the analytical form of Eq.~{\ref{eq:pmd_asym_amp}} (dashed lines), while the phases in (b) are compared to the exact values (crosses), taken from a direct time-independent calculation of $\Delta \phi(\vec{k}) \equiv \text{arg}[\braket{\psi_{\vec{k}} | \hat{\mu} | 2p\sigma_{u}}] - \text{arg}[\braket{\psi_{\vec{k}} | \hat{\mu} | 1s\sigma_{g}}]$.}
    \label{fig:R2}
\end{figure}

We fit these $\tau$-dependent oscillations to a generic cosine function $f(\tau) = A\cos{(\omega \tau + \varphi)}$ for each $\theta$ (for each horizontal slice in Fig.~{\ref{fig:R1}}), where $A \geq 0$. We obtain two separate measurements of the CM period, one from $\mathcal{A}[\hat{z}]$ and another from $\mathcal{A}[\hat{x}]$, both of which are consistent with the exact period of $349.3\ \text{as}$. We also obtain the $\theta$-dependent amplitudes $A$ and phases $\varphi$, which are plotted in Figure~{\ref{fig:R2}} for both the the parallel (hollow blue circles) and perpendicular (hollow red circles) cases. Here we show only $0^{\circ} \leq \theta \leq 90^{\circ}$ since the system is cylindrically symmetric about the $z$-axis. Whenever the amplitude in panel (a) goes to zero (crosses a node), the phase in panel (b) undergoes a $\pi$ phase jump. In the idealized case, these angles occur when the two-center interference (TCI) condition $kR\cos{\theta} = n\pi$, $n \in \mathbb{Z}$ is satisfied. However, as photoelectrons emitted near $\theta = 0^{\circ}$ undergo forward diffraction off the adjacent nucleus, Coulomb scattering introduces additional phase shifts that cause the observed features to deviate from the simple plane-wave prediction. This effect is worse in the parallel configuration, even as $\theta$ approaches $90^{\circ}$, because for the parallel case the vast majority of the photoelectron wavepacket is launched near $\theta = 0^{\circ}$, such that the final signal at any large angle $\theta$ is a coherent superposition of a wavepacket launched directly at that angle and a deflected wavepacket that started near $\theta = 0^{\circ}$ and was scattered off the adjacent nucleus. This interference between the two different pathways washes out the $\pi$ phase jumps in panel (a). By contrast, in the perpendicular case very few photoelectrons are launched near $0^{\circ}$, and so that interference is negligible.

\begin{figure}[t]
    \centering
    \includegraphics[width=0.95\columnwidth]{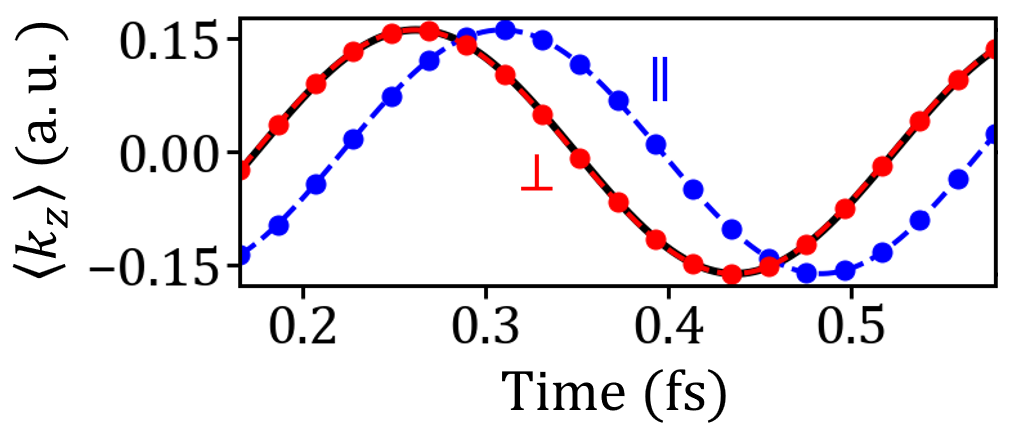}
    \caption{(solid black curve) Expectation value of the $z$-component of the linear momentum of the bound wavepacket $\langle k_{z} \rangle(t)$. (solid circles) PMD asymmetries $\mathcal{A}[\hat{\varepsilon}](k_{\circ}, \theta, \tau)$ for the parallel (blue) and perpendicular (red) configurations, integrated between $\theta = 75^{\circ}$ and $90^{\circ}$.}
    \label{fig:R3}
\end{figure}

Therefore, if the goal is to reconstruct the CM dynamics, the perpendicular configuration is preferred, for several reasons: (1) to suppress this two-center Coulomb scattering; (2) to avoid driving the CM dynamics; and (3) to obtain a stronger signal because the magnitude of the asymmetry is highest near $\theta = 90^{\circ}$ (see again the amplitude in Fig.~{\ref{fig:R2}}(a)). In Figure~{\ref{fig:R3}}, we integrate both $\mathcal{A}[\hat{z}](k_{\circ}, \theta, \tau)$ and $\mathcal{A}[\hat{x}](k_{\circ}, \theta, \tau)$ between $\theta = 75^{\circ}$ and $90^{\circ}$, and compare those signals (solid circles) to the expectation value of the $z$-component of the linear momentum of the bound wavepacket, denoted $\langle k_{z} \rangle (t)$---the derivative of Eq.~{\ref{eq:z_expec}} with respect to time (solid black curve). Both the parallel (blue) and perpendicular (red) cases are normalized and then fitted to generic cosine functions (dashed lines). The perpendicular configuration agrees perfectly with $\langle k_{z} \rangle (t)$, up to a sign because the TCI introduces a $\pi$ phase shift that depends on $\vec{k}$, as discussed in Section II.C. Thus $\mathcal{A}[\hat{x}](\vec{k}, \tau)$ is a direct measurement of both the frequency and the phase of the CM dynamics. Even the parallel configuration yields a signal that oscillates at the CM frequency, but with a non-trivial phase.

\begin{figure}[t]
    \centering
    \includegraphics[width=0.95\columnwidth]{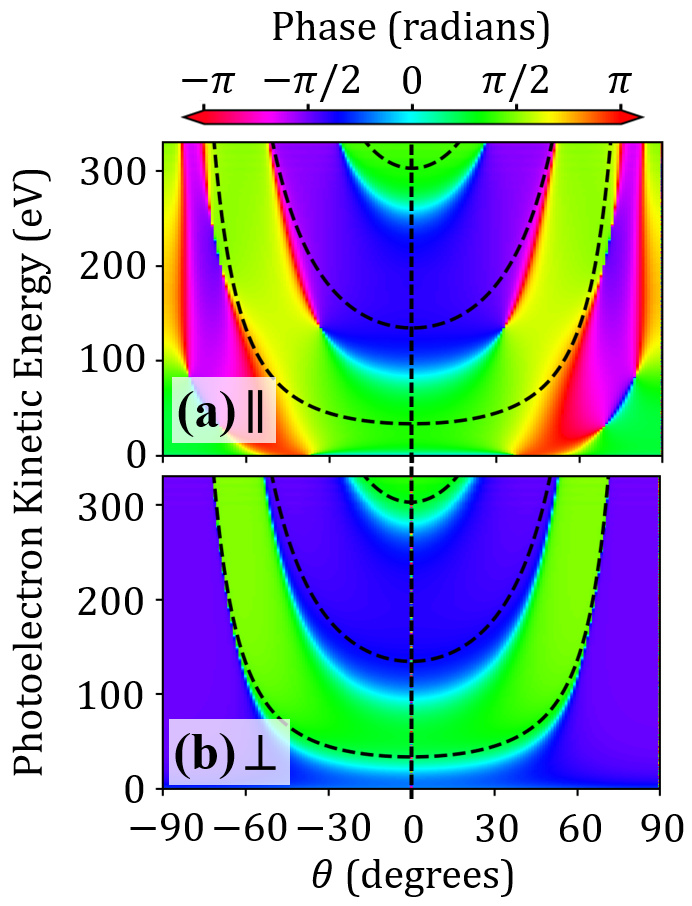}
    \caption{Explicit calculation of $\Delta \phi(\vec{k})$ for the (a) parallel and (b) perpendicular cases (colormap). Solutions to $kR\cos{\theta} = n\pi$ for $n = 1, 2, 3$ (the plane-wave approximation) are plotted with red dashed lines.}
    \label{fig:R4}
\end{figure}

Moving beyond this simplified model, we can directly calculate the photoelectron-momentum-dependent phase shift $\Delta \phi(\vec{k})$ by doing two separate time-independent calculations of $\mu_{\vec{k}g} \equiv \braket{\psi_{\vec{k}} | \hat{\mu} | 1s\sigma_{g}}$ and $\mu_{\vec{k}u} \equiv \braket{\psi_{\vec{k}} | \hat{\mu} | 2p\sigma_{u}}$ in ATTOMESA and then using Eq.~{\ref{eq:phase}}. For a fixed photoelectron kinetic energy of 270 eV (consistent with the time-dependent simulations), these values are plotted in Fig.~{\ref{fig:R2}}(b): blue crosses for the parallel case and red crosses for the perpendicular case. Because we set $\varphi_{0} = 0$, there is no offset between $\Delta \phi(\vec{k})$ and the phase of the oscillation defined by Eq.~{\ref{eq:pmd_asym2}} (solid circles in Fig.~{\ref{fig:R2}}(b)). For both cases, the agreement between the time-dependent and time-independent datasets is remarkable, even when the plane-wave approximation breaks down.

\begin{figure*}[t]
    \centering
    \includegraphics[width=0.95\textwidth]{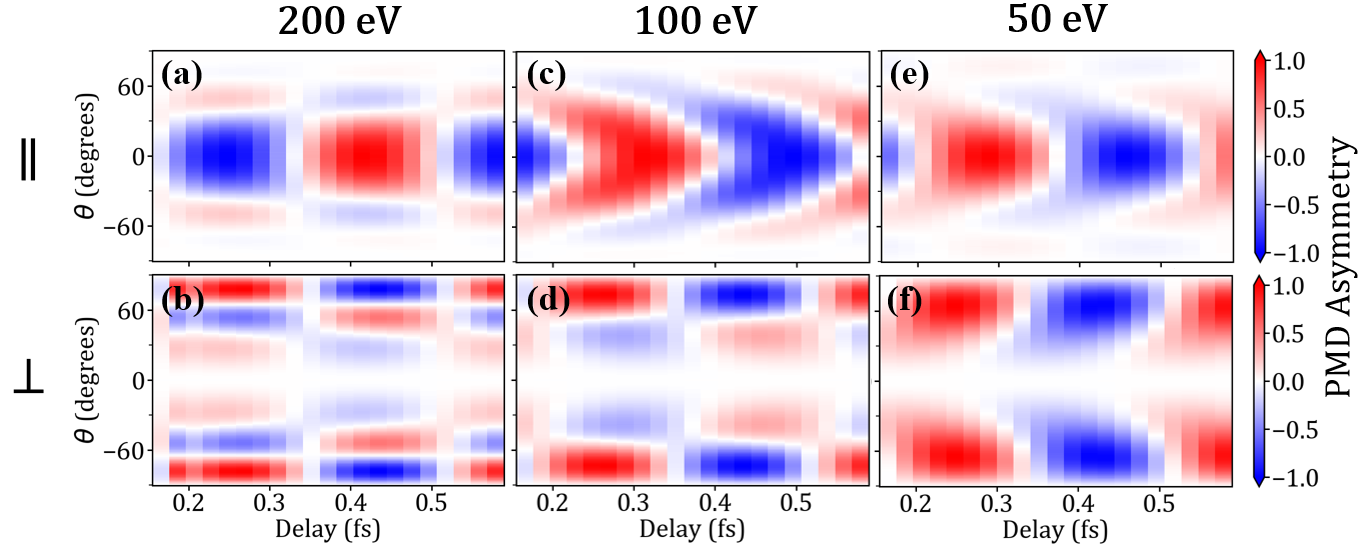}
    \caption{The angular dependence of the asymmetry of the delay-dependent PMDs $A(\vec{k}, \tau)$ at fixed photoelectron kinetic energies of $\omega - 30\ \text{eV}$, for a (a,b) 200-eV, (c,d) 100-eV, and (e,f) 50-eV laser pulse that is polarized (a,c,e) parallel or (b,d,f) perpendicular to the molecular axis.}
    \label{fig:R5}
\end{figure*}

In Figure~{\ref{fig:R4}} we plot $\Delta \phi(\vec{k})$ for $0^{\circ} \leq \theta \leq 90^{\circ}$ and a wide array of photoelectron kinetic energies. Here the parabola-like shape of the TCI features with respect to energy and angle become apparent; under the plane-wave approximation, $\pi$ phase jumps occur at 
\begin{equation}\label{eq:tci_cond}
    E = \frac{1}{2} \left(\frac{n\pi}{R}\right)^{2} \sec^{2}\theta\ .
\end{equation}
These curves are shown in Fig.~{\ref{fig:R4}} (red dashed lines) for $n=1, 2,$ and $3$. At $\theta = 0^{\circ}$, according to Eq.~{\ref{eq:tci_cond}} the energies at which the destructive interference occurs are $33.57$, $134.28$, and $302.13$ eV; however, in reality these $\theta \approx 0^{\circ}$ energies are red-shifted because photoelectrons ejected from one nucleus are accelerated towards the other due to the residual ionic potential, thus accumulating phase faster than in the plane-wave case. As expected, the agreement between $\Delta \phi(\vec{k})$ and the plane-wave approximation improves as $\theta$ approaches $90^{\circ}$. 

Keeping the intensity and total pulse duration constant, we perform the analysis of Fig.~{\ref{fig:R1}} for 200-eV, 100-eV, and 50-eV pulses. The PMD asymmetries $\mathcal{A}[\hat{z}](k_{\circ}, \theta, \tau)$ and $\mathcal{A}[\hat{x}](k_{\circ}, \theta, \tau)$ (where $k_{\circ} = 3.53$, $2.27$, and $1.21\ \text{a.u.}$, respectively) are shown in Figure~{\ref{fig:R5}, while the fitted $\theta$-dependent phases are shown in Figure~{\ref{fig:R6}}. (The full four-dimensional datasets are shown in Figures S2 through S4.) In Fig.~{\ref{fig:R4}} the vertical dashed lines in each panel indicate at what angles the $\pi$ phase jumps occur under the plane-wave approximation. The 200-eV data of Fig.~{\ref{fig:R6}}(a) is most consistent with the plane-wave model, in that the distortions of the phase near $\theta = 0^{\circ}$ are less pronounced. This is because the photoelectron energy of 170 eV falls in between the $n=2$ and $3$ TCI features. Regardless, the phases from the delay-dependent calculations again match well with the time-independent calculation of $\Delta \phi(\vec{k})$ -- horizontal slices of Fig.~{\ref{fig:R4}} at photoelectron kinetic energies at 170, 70, and 20 eV, respectively.

\begin{figure}[t]
    \centering
    \includegraphics[width=0.95\columnwidth]{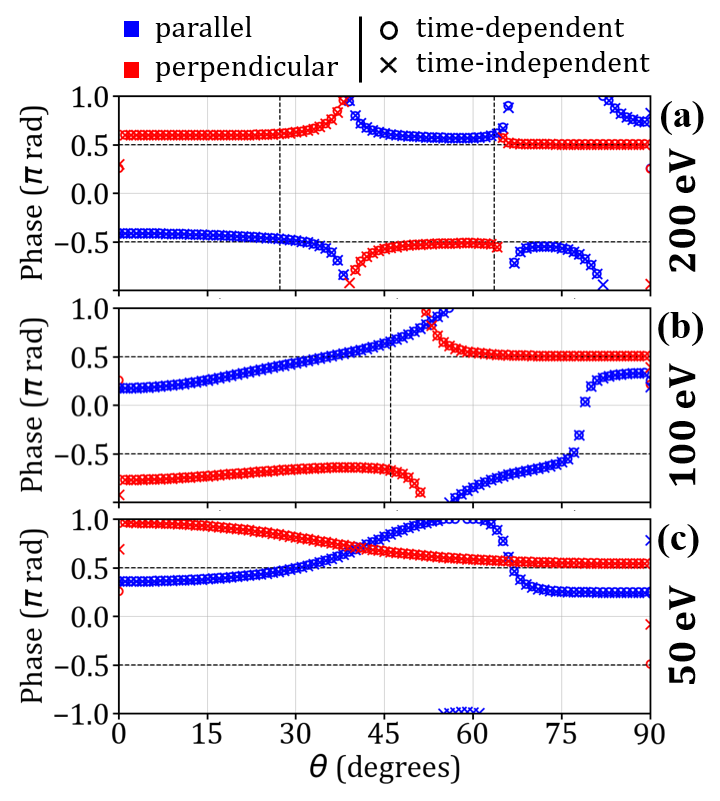}
    \caption{Fitted $\theta$-dependent phases for the delay-dependent PMD asymmetries for the parallel (blue) and perpendicular (red) cases, for the (a) 200-eV, (b) 100-eV, and (c) 50-eV pulses. These phases are again compared to the direct calculation of $\Delta \phi(\vec{k})$ -- horizontal slices in Fig.~{\ref{fig:R4}}.}
    \label{fig:R6}
\end{figure}

\begin{figure*}[t]
    \centering
    \includegraphics[width=0.9\textwidth]{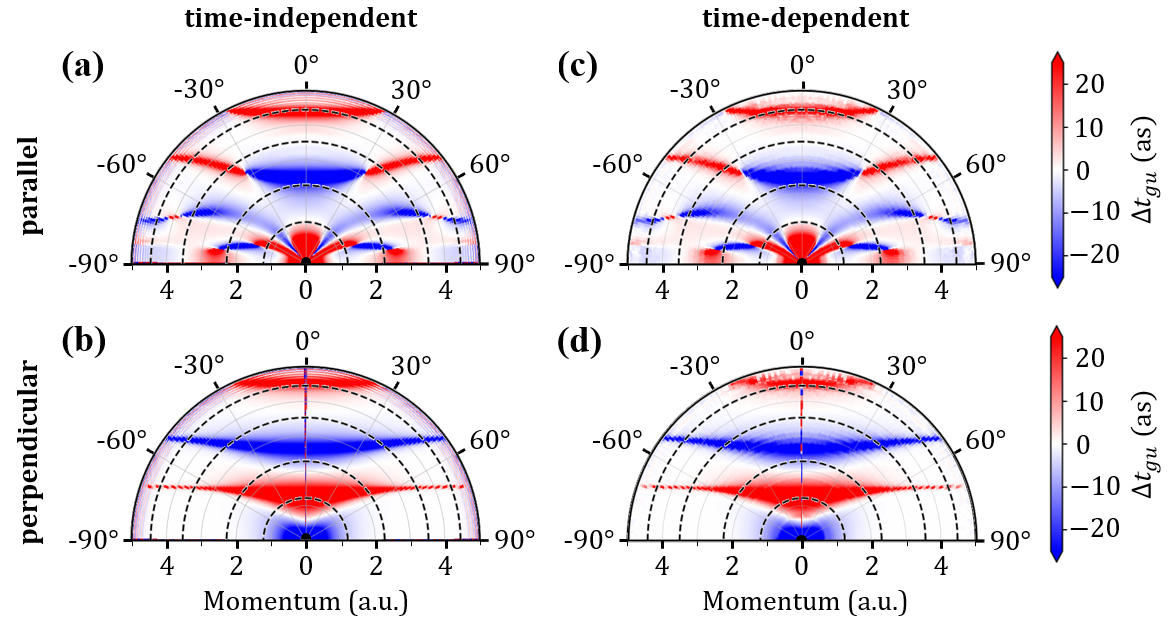}
    \caption{The differential photoionization time delay $\Delta t_{gu}(\vec{k})$ of Eq.~{\ref{eq:delta_t}} for when the laser is (a,b) parallel and (c,d) perpendicular to the molecular axis, calculated from (a,c) direct time-independent calculations and (b,d) the PMD asymmetries shown in Figs.~{\ref{fig:R1}}~and~{\ref{fig:R5}}. For panels (b) and (d), the 50-eV data is used from $k = 0.1$ to $1.75\ \text{a.u.}$, the 100-eV data is used from $k = 1.75$ to $2.75\ \text{a.u.}$, the 200-eV data is used from $k = 2.75$ to $4.0\ \text{a.u.}$, and the 300-eV data is used from $k = 4.0$ to $5.0\ \text{a.u.}$}
    \label{fig:R7}
\end{figure*}

\begin{figure}[t]
    \centering
    \includegraphics[width=0.85\columnwidth]{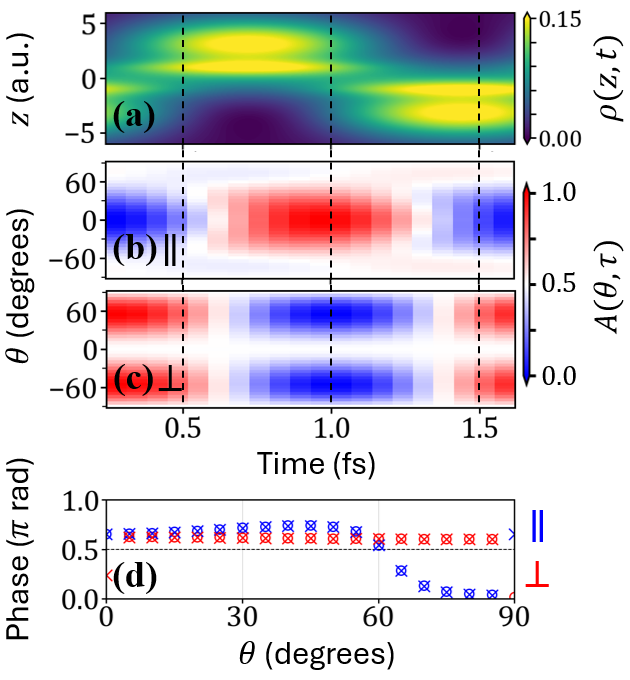}
    \caption{(a) Charge migration dynamics in $\text{H}_{2}^{+}$, starting from an initial superposition of the $\ket{2s\sigma_{g}}$ and $\ket{3p\sigma_{u}}$ states. (b,c) Using a 30-eV laser pulse, the asymmetry of the delay-dependent PMDs $\mathcal{A}(\vec{k}, \tau)$ at a fixed photoelectron energy of 10 eV. (d) Fitted phases for the $\mathcal{A}(\vec{k}, \tau)$, compared with a direct calculation of $\Delta \phi(\vec{k})$.}
    \label{fig:R8}
\end{figure}

Let us now consider the differential photoionization time delay $\Delta t_{gu}(\vec{k})$, defined by
\begin{align}\label{eq:delta_t}
    \Delta t_{gu}(\vec{k}) &\equiv \Delta t_{u}(\vec{k}) - \Delta t_{g}(\vec{k}) \nonumber\\
    &= \frac{\partial \Delta \phi (\vec{k})}{\partial E} = \frac{1}{k} \frac{\partial \Delta \phi (\vec{k})}{\partial k}\ .
\end{align}
In Figure~{\ref{fig:R7}}(a) we plot $\Delta t_{gu}(\vec{k})$ for the parallel case using the phase shift $\Delta \phi(\vec{k})$ from Fig.~{\ref{fig:R4}}(a), while in Fig.~{\ref{fig:R7}}(b) we plot the same thing but for the perpendicular configuration. Positive (red) values indicate that the photoelectron that was ionized from the \emph{gerade} orbital (in this case, $\ket{1s\sigma_g}$) was faster, and vice versa. Under the plane-wave approximation, the TCI features manifest as horizontal lines with alternating signs because the two-center interference condition depends exclusively on the $z$-component of the momentum: $kR\cos{\theta} = k_{z}R = n\pi$. The interference conditions alternate between symmetric and antisymmetric pathways (governed by the cosine and sine terms in Eqs.~{\ref{eq:ukg}} and \ref{eq:uku}, respectively), causing the phase to flip in opposite directions at each successive line. This behavior is most apparent in the perpendicular case, where Coulomb scattering effects are lessened, though there are still deviations near $\theta = 0^{\circ}$.

All of this information is also contained within $\mathcal{A}[\hat{z}](\vec{k}, \tau)$ and $\mathcal{A}[\hat{x}](\vec{k}, \tau)$; however, away from $k = k_{\circ}$ the amplitude of the asymmetry is extremely small, and so would be very difficult to detect experimentally. Note that $\Delta t_{gu}(\vec{k})$ is invariant with respect to the initial CM phase $\varphi_{0}$ because $\partial \varphi_{0}/\partial E \equiv 0$. There is very little noise in our time-dependent simulations, so we are able to extract $\Delta \phi(\vec{k})$ for $0 \leq k \leq 5\ \text{a.u.}$ using the four delay scans described above, taken at 50, 100, 200, and 300 eV. After taking the derivative with respect to photoelectron energy, we plot $\Delta t_{gu}(\vec{k})$ in Fig.~{\ref{fig:R7}}(c) and (d), respectively. Here the four values of $k_{\circ}$ are marked by black dashed lines, and we use a median filter to remove some radial aberrations that are due to zeros in the amplitude of the asymmetry. The agreement between panels (a) and (c) for the parallel case and between (b) and (d) for the perpendicular case is again remarkable. Thus, we have demonstrated that this technique allows us to reconstruct both the frequency and the phase of the underlying CM dynamics, as well as extract differential photoionization time delays as a function of photoelectron momentum, by exploiting the angular and delay dependence of molecular-frame photoelectron momentum distributions.

Finally, in Figure~{\ref{fig:R8}} we apply this technique to a different initial superposition of states in $\text{H}_{2}^{+}$:
\begin{equation}\label{eq:bound_wfn2}
    \ket{\psi_{\circ}(t)} = d_{g}e^{-iE_{g}t}\ket{2s\sigma_{g}} + d_{u}e^{-iE_{u}t}\ket{3p\sigma_{u}}\ ,
\end{equation}
where $d_{g} = \sqrt{0.7}$, $d_{u} = \sqrt{0.3}$, $E_{g} = -0.3608\ \text{H}$, and $E_{u} = -0.2554\ \text{H}$. Using Eq.~{\ref{eq:ff_dens}}, the CM dynamics, with a period of 1.442 fs, is shown in Fig.~{\ref{fig:R8}}(a). We then use a 30-eV, $10^{12}\ \text{W}/\text{cm}^{2}$, 4-optical-cycle pulse to obtain the delay-dependent PMD asymmetries $\mathcal{A}[\hat{z}](k_{\circ}, \theta, \tau)$ and $\mathcal{A}[\hat{x}](k_{\circ}, \theta, \tau)$ plotted in panels (b) and (c), respectively, with $k_{\circ} = 0.86\ \text{a.u.}$ (corresponding to a photoelectron energy of 10 eV). This photoelectron energy is not nearly high enough to meaningfully employ the plane-wave approximation, and so the fitted $\theta$-dependent phases in panel (d) do not converge towards $\pm \pi/2$. However, the phases extracted from $\mathcal{A}[\hat{z}](k_{\circ}, \theta, \tau)$ and $\mathcal{A}[\hat{x}](k_{\circ}, \theta, \tau)$ are indeed consistent with those directly calculated in ATTOMESA using Eq.~{\ref{eq:phase}}.

It is worth noting that while here we have focused entirely on homonuclear $\text{H}_{2}^{+}$, the underlying theoretical framework up to Eq.~{\ref{eq:pmd_asym2}} is readily generalizable for other diatomic systems, including heteronuclear molecules. In such systems, the absence of strict inversion symmetry lifts the restriction that locks the transition dipole phase difference to $\pm \pi/2$ under the plane-wave approximation. Consequently, extracting the absolute charge migration phase $\varphi_{0}$ in heteronuclear diatomic molecules would require \emph{ab initio} calculations (like the ones undertaken here) to account for the now-arbitrary $\Delta \phi(\vec{k})$ even at large $\theta$. Nonetheless, because the energy derivative isolates the photoionization time delay independently of any constant initial phase ($\partial \varphi_{0}/\partial E \equiv 0$), the extraction of $\Delta t_{gu}(\vec{k})$ remains robust and applicable across a broader class of diatomic molecules.

%%%%%%%%%%%%%%%%%%%%%%%%%%%%%%%%%%%%%%%%%%%%%%%%%%%%%%%%%%%%%%%%%%%%%%%%%
% IV. CONCLUSION
%%%%%%%%%%%%%%%%%%%%%%%%%%%%%%%%%%%%%%%%%%%%%%%%%%%%%%%%%%%%%%%%%%%%%%%%%

\section{Conclusion}

In summary, we have demonstrated that molecular-frame photoelectron momentum distributions (PMDs) provide a powerful, differential probe of ultrafast charge migration (CM) dynamics in small molecules. Using $\text{H}_{2}^{+}$ as a benchmark system, we showed that the asymmetry of the delay-dependent PMD oscillates at the fundamental frequency of the underlying electronic superposition, mapping directly onto the momentum expectation value of the bound wavepacket.

Our analysis reveals that employing a laser pulse polarized perpendicular to the molecular axis is particularly advantageous: it effectively suppresses two-center Coulomb scattering and forward-diffraction artifacts, allowing the PMD asymmetry to faithfully reflect the phase and frequency of the CM process. Furthermore, by systematically combining delay scans across multiple photoelectron kinetic energies, we successfully extracted the photoelectron-momentum-dependent phase shift and mapped the differential photoionization time delay ($\Delta t_{gu}$) between the participating gerade and ungerade molecular orbitals. Finally, we verified the broader utility of this interferometric approach by applying it to alternative initial state superpositions with distinct oscillation periods. 

%Looking forward, we believe that this methodology can be expanded (...)

\bibliographystyle{apsrev}
\bibliography{bibliography.bib}

\end{document}